\documentclass[11pt,letterpaper]{article}
\usepackage[T1]{fontenc}
\usepackage[margin=1in,top=0.95in,bottom=1in]{geometry}
\usepackage{amsmath,libertine}
\usepackage[libertine]{newtxmath}
\usepackage{booktabs,tabularx,tikz,microtype}
\usepackage[numbers,sort&compress]{natbib}
\usepackage[font=small,labelfont=bf]{caption}
\usepackage{placeins}
\usepackage[colorlinks=true,allcolors=blue!45!black]{hyperref}
\hypersetup{pdftitle={Can Players Follow the Equilibrium? Auditing Observation Rules in Imperfect-Information Games},pdfauthor={Jialiang Yao}}
\newcommand{\Description}[1]{}
\title{\LARGE\bfseries Can Players Follow the Equilibrium? Auditing Observation Rules in Imperfect-Information Games}
\author{Jialiang Yao\textsuperscript{1}\\[4pt]
\small \textsuperscript{1}Department of Statistics and Operations Research,\\
\small University of North Carolina at Chapel Hill, Chapel Hill, NC, USA}
\date{}
\begin{document}
\maketitle
\begin{abstract}
A solver can certify an equilibrium that requires a bidder to see a sealed bid. A best response computed under the same observation rules can leave the error undetected. We identify the pairs of histories that every optimal strategy must distinguish and the minimum number of pairs that a single optimal strategy must distinguish in total. We audit information sets in Goofspiel and one-die Liar's Dice. In Goofspiel with revealed bids, we count pairs assigned different reply distributions and match complete strategies to independently computed lower bounds. We also check how language models translate written rules into visibility tables. In four rounds, 97 of 4,056 pairs are individually necessary for optimality from the start, yet a single optimal strategy needs at least 131 with randomized replies or 138 with pure replies. Subgame perfect equilibria share 2,386 required pairs, with a minimum of 2,409 in one equilibrium. Local checks miss 12 of the 19 incorrect tables among 240 generated, with all 12 misses from two of six rule pairs. Equal replies that are feasible separately can conflict in a single strategy. To attain the minimum of 131, the second bidder must randomize at some decision in each of rounds two and three. A pure strategy attains the minimum under subgame perfection.
\end{abstract}
\par\normalsize
\section{Introduction}

Suppose the first prize drawn in four-round Goofspiel is worth one point. Both players hold cards 1 through 4. A solver recommends that the second bidder play 2 against a bid of 1 and 3 against a bid of 2. Both replies are optimal in the model. Under the rules, the first bid is still sealed when the second bidder acts.

Our implementation records the first bid, asks the second player to act, then compares the cards to award the prize. If the program includes the pending bid in the second player's observation, the solver can use it to choose a reply. An independent best-response calculation confirms the equilibrium of this altered game.

We audit the information available to each player by comparing pairs of decision histories. A split lets a player distinguish histories that the rules group together. A merge removes a distinction the rules allow. In both four-round Goofspiel and one-die Liar's Dice, exchanging one observation for another can introduce both errors while preserving the number of information sets.

Revealing every pending bid in Goofspiel separates 4,056 pairs of histories. For each pair in turn, we require the second bidder to use a common response distribution at those two histories and recompute the equilibrium. In 97 cases the first bidder can then guarantee a higher payoff at the start of the game. Every optimal strategy for the second bidder in the game with revealed bids must therefore distinguish those 97 pairs. Another 1,605 repairs improve the first bidder's position at the affected round but leave the initial value unchanged.

The 97 pairs do not suffice for any one strategy. To hold the first bidder to $-2$ points from the start, the second bidder needs at least 131 distinctions with randomized replies and 138 with pure replies. We certify the minima by matching the best responses to complete strategies with lower bounds computed from the scoring rules. Randomization in the second and third rounds suffices to attain 131.

Requiring optimal play after every bid changes both the count and the role of randomization. All subgame perfect equilibria share 2,386 required pairs. The smallest number distinguished by one such equilibrium is 2,409, and a pure strategy attains it. We characterize when the common requirements can be met without extra distinctions and test the criterion in three to five rounds.

In the two games we changed the observation rules by hand. To study errors during translation, we asked language models to read short rules and record which fields each player could see. Two errors repeatedly passed local checks. The generated tables hid a label on a public tray or exposed an opponent's private handbook. We trace each error to a decision and examine whether a subsequent edit restores the intended permissions.

\begin{table*}[!ht]
\caption{Equilibrium values for player 0 in win/loss units or prize points. Dice values and best responses are numerical. Goofspiel values are exact, with a floating-point residual in the hidden game's exploitability. Both evaluators use the observations of the model being solved.}
\label{tab:games}
\centering
\small
\begin{tabular}{@{}llrrrr@{}}
\toprule
Game & Adapter & Histories & Player-0 value & Exploitability & Split pairs \\
\midrule
One-die Liar's Dice & Intended & 4,141 & $0.5$ & $0$ & $0/5{,}220$ \\
                    & Both dice visible & 4,141 & $1.0$ & $0$ & $5{,}220/5{,}220$ \\
Four-round Goofspiel & Hidden commitment & 68,245 & $0$ & $3.82\times 10^{-17}$ & $0/4{,}056$ \\
                     & Pending bid visible & 68,245 & $-2$ & $0$ & $4{,}056/4{,}056$ \\
\bottomrule
\end{tabular}
\end{table*}

\section{Observation Audit}
\label{sec:audit}

An evaluator supplies decision histories, identified here by action paths including chance outcomes. For each acting player $i$, the reference observation $O_i(h)$ records the public history and private information that the rules make available at history $h$~\cite{info}. The candidate supplies an information-set key $\widehat I_i(h)$. We reject duplicate paths, mismatched domains, actors or legal action sets, and inconsistent action menus within an observation class. We compare actions by identity.

\paragraph{Counting disagreements.}
Among unordered pairs of distinct decisions by the same player, let $R$ contain pairs with equal reference observations and $K$ those with equal candidate keys. A split belongs to $R\setminus K$ and a merge to $K\setminus R$. For example, in Liar's Dice a player with die 1 must see the same opening against opponent dice 2 and 3. Figure~\ref{fig:goofspiel-leak} shows a corresponding pair for sealed bids.

We use standard pair counts for comparing partitions~\cite{hubert1985}. Let $n_{iok}$ count decisions by $i$ with observation $o$ and key $k$. Dots denote sums over an index. Then
\[
 |R|=\sum_{i,o}\binom{n_{io\cdot}}{2},\quad
 |K|=\sum_{i,k}\binom{n_{i\cdot k}}{2},\quad
 J=\sum_{i,o,k}\binom{n_{iok}}{2}.
\]
Each pair in the joint count $J$ agrees under both descriptions. Subtracting $J$ from $|R|$ and $|K|$ gives the split and merge counts, respectively. Potential splits number $|R|$. Potential merges comprise the remaining same-actor pairs. With hash tables, counting and retaining one witness of each error type take an expected linear number of dictionary operations in the number of decisions, apart from enumerating histories and constructing keys.

On the supplied histories, both counts vanish exactly when $R=K$. The candidate then reproduces the evaluator's partition for each player up to a renaming of the keys. For each game we solve, we also check the chance probabilities, legal actions and perfect recall.

\paragraph{Strategy transfer.}
Suppose the models agree on the decision histories and legal actions. Let $\widehat\sigma_i(\cdot\mid k)$ assign an action distribution to each candidate key $k$. With zero splits we can define a strategy on the reference observations by
\[
  \sigma_i(\cdot\mid o)=\widehat\sigma_i(\cdot\mid\widehat I_i(h)),
  \qquad O_i(h)=o.
\]
All histories with observation $o$ share a key, so the distribution is independent of the choice of $h$. A split permits different replies at the two histories, though a particular policy may still use the same reply. A merge can leave the policy playable while removing a profitable deviation.

With zero merges the same argument carries every reference policy into the candidate. With both counts zero the two models thus permit the same behavioral profiles and unilateral deviations. On an otherwise identical tree with the same chance probabilities and terminal utilities, every corresponding profile induces the same distribution over outcomes. Its payoffs, best-response values and exploitability agree.

\paragraph{A binary decision with four possible states.}
Let $x,y$ be independent fair bits. The player observes $x$ and guesses it for one point. Table~\ref{tab:bits} enumerates the 16 deterministic binary action maps on these four worlds, retaining maps constant within each candidate class. A split separates two worlds with the same $x$. A merge identifies two worlds with different $x$. There are two possible split pairs and four possible merge pairs. The two counts distinguish a lost observation from an extra one.

\begin{table}[!ht]
\caption{Feasible plans and optimal guessing probabilities under five observation rules. Each plan is a deterministic map from observations to guesses of $x$.}
\label{tab:bits}
\centering
\small
\begin{tabular}{@{}lrrrrr@{}}
\toprule
Key & Classes & Plans & Splits & Merges & Value \\
\midrule
$x$ & 2 & 4 & 0 & 0 & 1 \\
$1-x$ & 2 & 4 & 0 & 0 & 1 \\
$y$ & 2 & 4 & 2 & 2 & $1/2$ \\
Constant & 1 & 2 & 0 & 4 & $1/2$ \\
$(x,y)$ & 4 & 16 & 2 & 0 & 1 \\
\bottomrule
\end{tabular}
\end{table}

Replacing $x$ with $1-x$ simply renames the two classes. Replacing it with $y$ preserves the numbers of classes and plans but cuts the probability of a correct guess in half. A constant key also scores $1/2$ and passes the split check because it merges all four states. Observing $(x,y)$ splits both reference classes, yet the player can still guess $x$ perfectly. If the reward goes to guessing zero regardless of $x$, all five models have value one.

\section{Two Controlled Game Experiments}
\label{sec:games}

For each game in Table~\ref{tab:games}, we solve the intended and altered models separately. Given a strategy profile $\sigma$, we compute each player's best response over the information sets in the model that produced $\sigma$. The gain from deviating is
\[
  g_i(\sigma)=\max_{\tau_i}u_i(\tau_i,\sigma_{-i})-u_i(\sigma).
\]
We report exploitability as $(g_0+g_1)/2$. In Goofspiel, a separate evaluator computes these gains from terminal scores by traversing the full tree. It shares the solver's observation rules, which we check against the reference partition in Section~\ref{sec:audit}.

\subsection{One-die Liar's Dice}

Two players roll independent fair six-sided dice. Player 0 opens with quantity one and chooses a face. After the opening, the acting player challenges the previous bid or advances exactly one step along a fixed ladder ending at two sixes. The ladder orders quantity first and face second. Ones are wild for claims about other faces. A challenge awards the win to the bidder if the claim holds and to the challenger otherwise. Player 0 receives $+1$ for a win and $-1$ for a loss.

The intended information key contains the actor's own die and the public bids. The mutation makes both dice visible to each acting player. Both adapters pass the structural check over 4,141 histories, including 2,052 terminals. Their information-set counts are 348 and 2,088. We solve both with sequence-form linear programming~\cite{koller1996}. Independent best-response utilities for players 0 and 1 are $(0.5,-0.5)$ for the intended game and $(1,-1)$ for the leaked game. The reported player-0 value increases from 0.5 to 1.0, with zero measured exploitability in both adapters.

For each public decision history and own die, the observation contract compares every unordered pair of opponent dice. The pair generator reproduces all 5,220 pairs of a separately implemented manual enumeration. The intended adapter passes every pair. For the leaked adapter, all 5,220 pairs violate the information-set equality obligation, with no violation recorded in the other checked components.

\subsection{Four-round Goofspiel}

In the $n$-round game each player holds bid cards 1 through $n$, and the prizes have the same values. We begin with $n=4$. Each round reveals one remaining prize uniformly without replacement. Each player spends one remaining bid card. The larger bid wins the prize and tied bids discard it. Player 0's utility is the final score difference. Related Goofspiel variants have been solved with dynamic programming and matrix games~\cite{rhoads2012}.

Simultaneous bidding is represented by player 0 committing first and player 1 committing next. Both bids become public after the second commitment. While player 1 acts, the intended adapter hides player 0's card and leaves the public inventories unchanged. The mutation reveals this round's pending card to player 1. We check both trees in lockstep for identical chance, actions, transitions, and terminal payoffs.

\begin{figure}[!ht]
\centering
\begin{tikzpicture}[font=\fontsize{8.5}{10.5}\selectfont, line width=.45pt,
  panel/.style={draw, rounded corners=2pt, align=center, inner sep=4pt, text width=3.16cm},
  wide/.style={panel, text width=6.97cm, fill=black!5}]
\node[wide] (context) {\textbf{Player 1 is about to bid on prize 1}\\
No past bids. Both public inventories are $\{1,2,3,4\}$.};
\node[panel,anchor=north] (h1) at ([xshift=-1.88cm,yshift=-.32cm]context.south)
  {History $h_1$\\P0 has committed card 1};
\node[panel,anchor=north] (h2) at ([xshift=1.88cm,yshift=-.32cm]context.south)
  {History $h_2$\\P0 has committed card 2};
\draw[densely dashed] (h1.north) -- (h1.north |- context.south);
\draw[densely dashed] (h2.north) -- (h2.north |- context.south);
\node[anchor=north,align=center] (obs) at ([xshift=1.88cm,yshift=-.12cm]h1.south)
  {Same legal observation for player 1: $O_1(h_1)=O_1(h_2)$};
\node[panel,anchor=north,fill=black!5] at ([xshift=-1.88cm,yshift=-.12cm]obs.south)
  {\textbf{Hidden commitment}\\Same key\\$\widehat I_1(h_1)=\widehat I_1(h_2)$};
\node[panel,anchor=north,densely dashed] at ([xshift=1.88cm,yshift=-.12cm]obs.south)
  {\textbf{Leaked commitment}\\Distinct keys\\$\widehat I_1(h_1)\ne\widehat I_1(h_2)$};
\end{tikzpicture}
\caption{The first prize is 1. In the leaked game, player 1 must respond with 2 at $h_1$ and 3 at $h_2$ to guarantee the game value. The intended rules require one distribution at both histories.}
\Description{Player 1 is about to bid on prize 1. Both histories show the same inventories and no public bids. Player 0's pending card is 1 in one history and 2 in the other. The hidden adapter maps the two histories to one information set. The leaked adapter gives them different keys.}
\label{fig:goofspiel-leak}
\end{figure}

The exact dynamic program forms a continuation matrix $M$ for each public inventory and revealed prize. Entry $M_{ab}$ is the immediate score difference for bids $a,b$ plus the value of the remaining game. In the hidden version the stage value is $\max_x\min_y x^\mathsf{T}My$ over mixed actions. In the leaked version it is $\max_a\min_b M_{ab}$ because the second player can condition on the first player's realized action. The continuations are evaluated in the corresponding version of the game. The expanded profiles cover every information set, including those with zero equilibrium reach. We use an absolute tolerance of $10^{-10}$ for comparison with the independent evaluator.

Player 0's exact equilibrium value is 0 when both bids are hidden and $-2$ when the first bid leaks, for the root and for each of the four possible opening prizes. Both adapters pass perfect recall over 68,245 histories and 13,824 terminals. Player 0 has 17,476 information sets in either version. Player 1's count increases from 17,476 to 21,328. The audit generates 4,056 pairs for player 1 over full ordered histories, including comparisons off the equilibrium path. All pass in the intended game and all fail on the information-set key in the leaked game.

\subsection{Controls on the full decision domains}

Table~\ref{tab:controls} covers all 2,088 decisions in Liar's Dice and 38,804 in Goofspiel, including histories with zero equilibrium reach. We hide the acting player's die or replace it with the opponent's die. In Goofspiel the corresponding changes hide the opening prize from player 1 or replace it with the pending bid at that first decision. Both replacements introduce splits and merges while preserving the original class counts of 348 and 34,952. For these four variants we compare partitions directly, leaving perfect recall and equilibrium values unassessed.

\begin{table}[!ht]
\centering
\caption{Splits / merges. The last two rows use a separate domain with twice as many decisions in each game.}
\label{tab:controls}
\small
\begin{tabular}{@{}lrr@{}}
\toprule
Observation change & Dice & Goofspiel\\
\midrule
Original or renamed & 0 / 0 & 0 / 0\\
Reveal hidden data & 5,220 / 0 & 4,056 / 0\\
Hide legal data & 0 / 31,320 & 0 / 96\\
Replace at fixed count & 5,220 / 5,220 & 24 / 24\\
\midrule
Independent bit hidden & 0 / 0 & 0 / 0\\
Bit visible to player 1 & 6,480 / 0 & 29,440 / 0\\
\bottomrule
\end{tabular}
\end{table}

To isolate the effect of an uninformative observation, we draw an independent fair bit at the root of each game. The bit leaves transitions and payoffs unchanged. Both versions include the draw, but only one reveals it to player 1. Although the revelation creates thousands of splits, the original strategies, played identically for either draw, remain mutual best responses within $10^{-10}$. The values remain $0.5$ in Liar's Dice and $0$ in Goofspiel.

\section{The Value of Distinguishing Pending Bids}
\label{sec:repairs}

\paragraph{The second bidder's guarantee.}
Write $X$ for player 0's behavioral strategies, $Y$ for player 1's intended strategies and $Y^+$ for player 1's strategies with access to pending bids. We embed $Y$ in $Y^+$ by repeating the same distribution across every set of hidden bids. Player 0's feasible set and the payoff function on common profiles are unchanged. For any $y^+\in Y^+$, define
\[
  B(y^+)=\max_{x\in X} u_0(x,y^+).
\]
In Goofspiel, $\min_{y\in Y}B(y)=0$ and $\min_{y^+\in Y^+}B(y^+)=-2$. A strategy that assigns equal distributions within each audited pair belongs to $Y$, giving player 0 a best response worth at least zero. Every optimal second bidder in the leaked game must therefore distinguish at least one pair. The two-point gap measures the cost of imposing all the equalities together while keeping player 0's strategy space fixed. In Liar's Dice the change expands both players' strategy spaces.

\paragraph{A common response to opening bids 1 and 2.}
For the opening prize of 1 in Figure~\ref{fig:goofspiel-leak}, each entry of $M$ gives player 0's immediate score difference plus the expected continuation value with all later bids exposed. Rows and columns list bids 1 through 4 in order.
\[
M=\begin{pmatrix}
-1&-2&1&3\\
-1&-1&-2&1\\
-4&-1&-1&-2\\
-8&-4&-2&-1
\end{pmatrix}.
\]
The first two rows have unique minima of $-2$ at columns 2 and 3, respectively. Each opening prize has value $-2$ and probability $1/4$. Player 0 can choose a best response separately for each prize. Consequently, a second bidder who fails to minimize either row allows player 0 to secure more than $-2$ after prize 1, with no compensating gain possible on other prizes. This identifies a specific pair that every optimal leaked strategy must distinguish, even if a particular first bidder never plays one of the rows.

Now require identical response distributions only for rows 1 and 2 at this opening. Player 1 can still distinguish rows 3 and 4. Mixing rows 1 and 2 with probabilities $(1/4,3/4)$ gives player 0 at least $-5/4$ against every common reply. Mixing columns 2 and 3 with probabilities $(3/4,1/4)$ holds both rows to $-5/4$. The other row minima are $-4$ and $-8$. The conditional value is therefore $-5/4$, and averaging over opening prizes gives
\[
  \tfrac14(-5/4)+\tfrac34(-2)=-29/16.
\]
A common response at this pair alone thus raises player 0's initial value by $3/16$ of a point.

\subsection{Individual repairs and necessary distinctions}

For each pair $e$ in this post-hoc analysis, let $Y_e\subseteq Y^+$ contain all strategies that assign the same response distribution to the two histories in $e$. All other pending bids remain visible. Player 0's gain at the start of the game is
\[
  \Delta_e=\min_{y\in Y_e} B(y)-\min_{y\in Y^+} B(y).
\]
\textbf{Necessity criterion.} For a pair $e$, $\Delta_e>0$ if and only if every optimal strategy for player 1 in the leaked game assigns different response distributions to the two histories in $e$.

\emph{Proof.} The inclusions $Y\subseteq Y_e\subseteq Y^+$ give $\Delta_e\geq 0$. Both minima are attained because the strategy spaces are compact and $B$ is continuous. A leaked optimum satisfying the equality belongs to $Y_e$ and gives $\Delta_e=0$. Conversely, when $\Delta_e=0$, any minimizer in $Y_e$ is also a leaked optimum. The minimizing strategy may differ from one zero-gain pair to another.

\paragraph{Computing a repair.}
Fix an ordered public history, current prize and pair of distinct remaining bids. Group the two bids into one block and leave every other bid in a singleton. Player 1 sees the block. Within each block the players solve a zero-sum matrix game with the indicated rows and all remaining columns. Player 0 can select the best block, and player 1 can choose a minimizing reply independently in each. We call the increase in this conditional value the local gain. To find $\Delta_e$ we recompute the ancestors and average over opening prizes. Weighting by the original equilibrium reach would hold earlier choices fixed.

\begin{table}[!ht]
\caption{All single repairs from the fully leaked game. The last three columns are mutually exclusive. Local only means a positive conditional gain and zero initial gain.}
\label{tab:census}
\centering\small
\begin{tabular}{@{}lrrrr@{}}
\toprule
Round & Pairs & Initial gain $>0$ & Local only & Neither\\
\midrule
1 & 24 & 16 & 0 & 8\\
2 & 576 & 37 & 177 & 362\\
3 & 3,456 & 44 & 1,428 & 1,984\\
4 & 0 & 0 & 0 & 0\\
\midrule
Total & 4,056 & 97 & 1,605 & 2,354\\
\bottomrule
\end{tabular}
\end{table}

Table~\ref{tab:census} counts each pair once, including pairs that a given equilibrium never reaches. There are no pairs in round 4 because each player has one card left. Of the 1,702 repairs that improve the local value, 97 raise the initial value. The largest gain across all rounds occurs at opening prize 3 for bids 1 and 3 (Figure~\ref{fig:opening}). It raises the initial value by $3/8$ to $-13/8$.

\begin{figure}[!ht]
\centering
\begin{tikzpicture}[x=.94cm,y=.51cm,font=\footnotesize]
\node[anchor=east] at (-.54,0) {Prize};
\foreach \a/\b in {0/1--2,1/1--3,2/1--4,3/2--3,4/2--4,5/3--4}
  \node at (\a,0) {\b};
\foreach \p in {1,2,3,4} \node at (-1,-\p) {\p};
\node[minimum width=.91cm,minimum height=.48cm,inner sep=0pt,fill=teal!30] at (0,-1) {$3/16$};
\node[minimum width=.91cm,minimum height=.48cm,inner sep=0pt,fill=teal!17] at (1,-1) {$1/16$};
\node[minimum width=.91cm,minimum height=.48cm,inner sep=0pt,fill=black!5] at (2,-1) {$0$};
\node[minimum width=.91cm,minimum height=.48cm,inner sep=0pt,fill=teal!17] at (3,-1) {$1/16$};
\node[minimum width=.91cm,minimum height=.48cm,inner sep=0pt,fill=black!5] at (4,-1) {$0$};
\node[minimum width=.91cm,minimum height=.48cm,inner sep=0pt,fill=black!5] at (5,-1) {$0$};
\node[minimum width=.91cm,minimum height=.48cm,inner sep=0pt,fill=teal!31] at (0,-2) {$1/5$};
\node[minimum width=.91cm,minimum height=.48cm,inner sep=0pt,fill=teal!36] at (1,-2) {$1/4$};
\node[minimum width=.91cm,minimum height=.48cm,inner sep=0pt,fill=black!5] at (2,-2) {$0$};
\node[minimum width=.91cm,minimum height=.48cm,inner sep=0pt,fill=teal!42] at (3,-2) {$3/10$};
\node[minimum width=.91cm,minimum height=.48cm,inner sep=0pt,fill=teal!23] at (4,-2) {$3/25$};
\node[minimum width=.91cm,minimum height=.48cm,inner sep=0pt,fill=black!5] at (5,-2) {$0$};
\node[minimum width=.91cm,minimum height=.48cm,inner sep=0pt,fill=teal!28] at (0,-3) {$1/6$};
\node[minimum width=.91cm,minimum height=.48cm,inner sep=0pt,fill=teal!49] at (1,-3) {$3/8$};
\node[minimum width=.91cm,minimum height=.48cm,inner sep=0pt,fill=black!5] at (2,-3) {$0$};
\node[minimum width=.91cm,minimum height=.48cm,inner sep=0pt,fill=teal!36] at (3,-3) {$1/4$};
\node[minimum width=.91cm,minimum height=.48cm,inner sep=0pt,fill=teal!36] at (4,-3) {$1/4$};
\node[minimum width=.91cm,minimum height=.48cm,inner sep=0pt,fill=teal!28] at (5,-3) {$1/6$};
\node[minimum width=.91cm,minimum height=.48cm,inner sep=0pt,fill=black!5] at (0,-4) {$0$};
\node[minimum width=.91cm,minimum height=.48cm,inner sep=0pt,fill=teal!13] at (1,-4) {$1/40$};
\node[minimum width=.91cm,minimum height=.48cm,inner sep=0pt,fill=teal!28] at (2,-4) {$1/6$};
\node[minimum width=.91cm,minimum height=.48cm,inner sep=0pt,fill=black!5] at (3,-4) {$0$};
\node[minimum width=.91cm,minimum height=.48cm,inner sep=0pt,fill=teal!48] at (4,-4) {$5/14$};
\node[minimum width=.91cm,minimum height=.48cm,inner sep=0pt,fill=teal!32] at (5,-4) {$3/14$};
\end{tikzpicture}
\caption{Initial gain in points from requiring a common reply to the two bids in each column. Darker cells mark larger gains. Each cell starts from the same fully leaked game.}
\Description{Four opening prizes by six pairs of bids. Sixteen repairs raise the initial value. The maximum is three eighths of a point for prize 3 and bids 1 and 3.}
\label{fig:opening}
\end{figure}

\paragraph{Necessary distinctions under approximate play.}
A second bidder is $\varepsilon$-optimal if $B(y)\leq -2+\varepsilon$, where $\varepsilon\geq 0$ is measured in points. Since the minimum of $B$ over $Y_e$ is $-2+\Delta_e$, every $\varepsilon$-optimal bidder must distinguish $e$ exactly when $\Delta_e>\varepsilon$. At equality the constrained minimizer already meets the tolerance.

As a post-hoc summary of the same gains, the number of required distinctions falls from 97 at zero tolerance to 58 at $1/20$, 18 at $1/10$ and three at $1/4$. Eight pairs gain exactly $1/10$ and drop out at that threshold. At $3/8$ each equality is individually compatible with approximate play. Enforcing all equalities still costs two points. These tolerances bound a single player's worst-case loss against a best response, whereas Table~\ref{tab:games} averages two deviation gains.

\paragraph{Propagation of a local gain.}
At an earlier, fully leaked round let $m_{ab}$ be the payoff in the affected cell, $c$ the minimum over the other columns in row $a$, and $v$ the maximum of the original row minima. If the repaired child gains $d$ and is one of $k$ equally likely next prizes, the gain at this parent is
\[
  \max\{0,\min(m_{ab}+d/k,c)-v\}.
\]
Only row $a$ can improve. Another column can cap its minimum, or another row can remain better. For example, let prize 1 draw bids $(1,1)$, followed by prize 2. Joining bids 2 and 3 in round 2 gains $1/2$ locally. In the opening matrix above, only the upper-left entry increases, from $-1$ to $-5/6$. Column 2 still gives $-2$ in that row. The opening value and initial value stay unchanged.

\subsection{Optimal play after every bid}

A bidder who protects the value of a round may still pass up a better reply once the first bid is known. In the opening matrix $M$, replying 2 to bids 1 and 4 gives player 0 payoffs of $-2$ and $-4$. With minimizing replies elsewhere the maximum stays at $-2$. After bid 4, however, player 1 can lower the payoff to $-8$ by playing 1.

Fix a context $c$ consisting of the ordered public history and the current prize. Let $M^c$ include optimal continuation payoffs and write $A_c(a)=\arg\min_b M^c_{ab}$. We count a pair as distinguished when the two response distributions differ, including at histories reached with probability zero. Local optimality starts at $c$, before the first bid. Subgame perfection requires optimal play also after each bid~\cite{osborne1994}.

\paragraph{Proposition 1.}
In the fully revealed game, every subgame perfect equilibrium (SPE) distinguishes bids $a,a'$ at $c$ if and only if
\[
 A_c(a)\cap A_c(a')=\varnothing.
\]
The pairs required for optimality from the start form a subset of those required locally, which in turn form a subset of those required in every SPE.

\emph{Proof.} Each pending bid starts a separate subgame. Backward induction fixes the continuation values, so the support of each reply lies in the minimizing set for that row. If the sets intersect, use a common minimizer at both nodes and complete the remaining choices by backward induction. This construction uses the separate nodes of the fully revealed game.

An SPE with equal replies restricts to a local equilibrium with equal replies. Now suppose a local minimizing strategy allows equality at $c$. Replace player 1's continuation there in a backward induction solution. The best-response value for player 0 against this fixed continuation is still the original value at $c$. No information set crosses the subtree boundary. Taking maxima at earlier first bids and expectations at chance nodes and fixed replies therefore preserves the initial best-response value. This gives a root-optimal strategy with equal replies. The two contrapositives establish the inclusions.

\subsection{The minimum over complete equilibria}

Let $D(s)$ contain the pairs distinguished by the second bidder in an SPE $s$, and let $\mathcal S$ be the set of all SPEs. The number $F$ of individually required pairs satisfies
\[
 F=\left|\bigcap_{s\in\mathcal S} D(s)\right|
 \ \leq\ K=\min_{s\in\mathcal S}|D(s)|.
\]
In four rounds, suppose prize 1 drew bids 1 and 4, and the next prize is 2. The minimizing sets for bids 2, 3 and 4 are $\{2\}$, $\{1,2\}$ and $\{1\}$. Only bids 2 and 4 force distinct replies. The reply to bid 3 can agree with either neighbor, but a single strategy must distinguish at least two pairs here.

\paragraph{Proposition 2.}
A pure SPE attains $K$. At each context draw an edge between bids whose minimizing sets intersect. Then $K=F$ exactly when the bids in each connected component at every context have a common minimizing reply.

\emph{Proof.} Replace each reply distribution by the smallest bid in its support. Equal distributions stay equal, and every selected bid still minimizes its row. Player 0 can use a pure maximizing bid. This preserves subgame perfection without increasing the count. Contexts have independent choices and disjoint sets of pairs, so their minima add.

To attain $F$, a strategy must agree across every edge and thus throughout each component. Its common support must lie in the intersection of all the minimizing sets there. Conversely, choosing one common reply per component realizes every feasible equality at once. Bids in different components already have disjoint minimizing sets.

\begin{table}[!ht]
\caption{Pairs of histories in Goofspiel with revealed bids. Root and local counts use the start of the game and the current prize, respectively. $F$ counts pairs required in every SPE and $K$ is the minimum count in one SPE.}
\label{tab:spe}
\centering\small
\setlength{\tabcolsep}{3.3pt}
\begin{tabular}{@{}rrrrrrr@{}}
\toprule
Rounds & Pairs & Root & Local & $F$ & $K$ & $K-F$\\
\midrule
3 & 63 & 0 & 20 & 32 & 32 & 0\\
4 & 4,056 & 97 & 1,702 & 2,386 & 2,409 & 23\\
5 & 507,050 & 2,275 & 231,418 & 300,508 & 302,867 & 2,359\\
\bottomrule
\end{tabular}
\end{table}

In Table~\ref{tab:spe}, 23 contexts in four rounds contribute one extra pair each, all in round two. In five rounds 2,330 contexts contribute 2,359 extra pairs. Each pair has equal weight. With $m$ of the original $n$ cards left per player, the ordered prefixes, prizes and bid pairs give $(n!/m!)^3 m\binom{m}{2}$ comparisons.

\paragraph{Inferring necessity from several equilibria.}
At four rounds, choosing the smallest minimizer, the largest minimizer or a uniform mixture over minimizers distinguishes 2,556, 2,585 or 2,754 pairs, respectively. All three distinguish 2,387 pairs in common. After prize 3 draws bids 1 and 2 and prize 2 appears, bids 2 and 3 allow replies $\{3\}$ and $\{1,3,4\}$. All three policies distinguish this pair. A fourth plays 3 against both and otherwise takes the smallest minimizer. The intersection falls to 2,386, matching the exhaustive test in Proposition 1.

\paragraph{Independent checks.}
A separate recursion from terminal scores checks the minimizing sets and all three necessity tests for every pair at each size. We compute $K$ both by enumerating pure minimizing replies and by partitioning bids into blocks admitting a common minimizer to maximize the number of within-block pairs. Full-tree best responses verify the profiles at three and four rounds. An exact recursion using remaining cards and prizes checks the three standard policies and a minimum-count policy at all sizes. Past scores add a constant against these policies. All four have zero exploitability and give player 0 values of $0$, $-2$ and $-5$ at three, four and five rounds, respectively. The support tests check optimality off the equilibrium path.

\paragraph{Two opening repairs.}
Rankings based on individual gains can also mislead when choosing two equalities. In four rounds the 60 choices give seven distinct partitions per opening prize. At prize 3 choosing the two largest individual gains, with either tie choice, yields $3/8$ after both equalities are imposed. Recomputing the marginal gain after the first choice attains the optimum of $7/18$, an improvement of $1/72$. Both methods attain the optimum at the other three prizes. Separate linear programs check the 24 single and 60 double opening gains to within $10^{-10}$.

\subsection{Minimum distinctions for optimal play from the start}
\label{sec:rootmin}

In four rounds the 97 required pairs give a lower bound on the cost of one strategy optimal from the start. To find the minimum, let $D(y)$ denote the pairs on which player 1's behavioral strategy $y$ gives different distributions. Let $Y_S$ allow randomization only in rounds in $S$, including at decisions with zero reach. For a budget of $k$ pairs define
\[
 V_S(k)=\min_{\substack{y\in Y_S\\ |D(y)|\leq k}}B(y).
\]
Fixing which pairs may differ imposes closed equalities elsewhere. The feasible set is a finite union of compact sets and contains a strategy constant across pending bids at each context. Thus the minimum is attained. Write $K_S$ for the least budget attaining the unrestricted initial value. Any difference in distributions counts, however small.

\paragraph{Proposition 3.}
In four-round Goofspiel with revealed bids, the least budget giving $V_S(k)=-2$ is 131 for unrestricted behavioral replies and 138 for pure replies. In three rounds both minima are zero.

\begin{table}[!ht]
\caption{Four-round strategies at adjacent budgets. The same fixed first bidder earns $-2$ against all four. The final column gives the first bidder's best response and equals $V_S(k)$ in these cases.}
\label{tab:adjacent}
\centering\small
\setlength{\tabcolsep}{4pt}
\begin{tabular}{@{}lrrr@{}}
\toprule
Replies & Budget $k$ & Pairs used & Best response\\
\midrule
Behavioral & 130 & 130 & $-32753320/16439031$\\
Behavioral & 131 & 131 & $-2$\\
Pure & 137 & 136 & $-47/24$\\
Pure & 138 & 138 & $-2$\\
\bottomrule
\end{tabular}
\end{table}

\emph{Proof by computation.}
For the upper bounds we construct complete strategies and evaluate their actual costs and best responses on the full tree with rational arithmetic. For the lower bounds a separate recursion starts from terminal scores and uses the first bidder's guarantees. Table~\ref{tab:adjacent} gives the matching values.

\paragraph{Constructing strategies.}
At a prize with $m$ remaining bids, partition the rows into blocks $G$ with a common reply in each block. The cost at this decision is
\[
 \binom{m}{2}-\sum_G\binom{|G|}{2}
\]
when the blocks are the equality classes of the distributions. For each row and reply, add the immediate score to a chosen continuation value. In a block, choose one column or a distribution over columns to minimize the largest expected row payoff. Player 0 can choose the best block. Costs add over distinct histories, including every row paired with a positive-probability reply. Unused replies receive complete zero-cost continuations. At a prize draw, add costs but average values. We retain undominated cost and value pairs and recover strategies by tracing their choices back through the tree.

At the four-card behavioral opening we search near the optimum, keeping conditional values at most $-19/10$. We use the resulting strategies only as upper bounds. Their verification and the lower bounds below require no assumption about completeness of the search.

\paragraph{Lower bounds in continuations.}
For any actual continuation $y$ at a subtree $h$, we retain a point $(k,L)$ with $k\leq |D_h(y)|$ and $L\leq B_h(y)$, counting only future scores and pairs. Terminal nodes give $(0,0)$. At each prize we enumerate all row partitions, including the one induced by the actual strategy. For each cell take a child point by induction and add the immediate score to its lower bound. For a block with cell bounds $M_{ij}$, every row mixture $x$ guarantees at least $\min_j\sum_i x_i M_{ij}$ against a common reply. Taking the largest such guarantee over the tested mixtures preserves the bound. For pure replies we can test each common column directly. In a single row some column costs no more than the total and gives a bound at most the weighted average.

Taking maxima over blocks and expectations over prizes preserves the value inequality. Costs add in both cases. Replacing a point by one weakly smaller in both coordinates preserves both inequalities. Histories with the same inventories can reuse this calculation while choosing their budgets separately.

\paragraph{Opening certificates.}
Fix $T>-2$. For each opening prize $p$, we lower-bound the cost $c_p$ needed to hold player 0 strictly below $T$. We check all 15 partitions of the four bids. For pure replies we minimize the sum of necessary continuation costs over common columns. For a single row the same test suffices by the averaging argument above. For behavioral blocks of three or more rows a row mixture already guarantees at least $T$ at the thresholds used here, even with unrestricted continuation.

For a two-row behavioral block, let $x_j,y_j$ be the two cell bounds in column $j$. A mixture $t$ guarantees at least $T$ against that column if
\[
 t\in I_j=\{t\in[0,1]: t x_j+(1-t)y_j\geq T\}.
\]
To beat the threshold the intervals must have empty intersection. Either one is empty or two distinct columns give disjoint intervals. We enumerate these cases and charge only the necessary costs of the selected columns. Touching intervals still admit a guarantee. Add the block bounds and the cost of the partition, then minimize over partitions.

For behavioral replies, $T=-32379094/16439031$ gives $c_p$ of 37, 40, 22 and 32 in prize order. For pure replies, $T=-11/6$ gives 42, 40, 23 and 33. Below the respective sums of 131 and 138, at least one opening is worth at least $T$. Each other opening is worth at least $-2$. Thus
\[
 k<\sum_p c_p \quad\Longrightarrow\quad
 V_S(k)\geq (T-6)/4>-2.
\]
The lower-budget strategies in Table~\ref{tab:adjacent} attain these bounds. The pure strategy uses 136 pairs, so budgets 136 and 137 have the same value. At the two minimum budgets the verified strategies attain $-2$. In three rounds a pure strategy using zero pairs holds the first bidder to the unrestricted value of zero.

\subsection{Randomization across rounds}

\begin{table}[!ht]
\caption{Minimum pairs for an initial value of $-2$ when the second bidder may randomize only in the listed rounds. The fourth round has one legal reply.}
\label{tab:rounds}
\centering\small
\begin{tabular}{@{}lrlr@{}}
\toprule
Rounds & Minimum & Rounds & Minimum\\
\midrule
None & 138 & 1, 2 & 136\\
1 & 138 & 1, 3 & 134\\
2 & 137 & 2, 3 & 131\\
3 & 134 & 1, 2, 3 & 131\\
\bottomrule
\end{tabular}
\end{table}

Every optimal 131-pair strategy must mix at some decision in round two and at some decision in round three. Without mixing in round two it needs at least 134 pairs, and without mixing in round three it needs at least 136 (Table~\ref{tab:rounds}). Deterministic opening replies suffice. These statements apply to complete strategies, including decisions that play may never reach.

For each of the six intermediate permissions we restrict both recursions to pure replies in the remaining rounds. Each verified strategy attains $-2$. With $T=-1999999/1000000$, the opening certificates give a lower bound of $-7999999/4000000>-2$ one pair below each minimum. This strict bound suffices for minimality. We report only lower bounds at the preceding budgets for these six cases.

\section{Translating Rules into Observation Tables}
\label{sec:llm}

A single entry in a visibility table can change the information set at a decision. Marking the pending bid as visible, for example, separates the two histories in Figure~\ref{fig:goofspiel-leak}. Omitting a public observation can have the reverse effect. In the translation task, we compare the errors detected by checking the generated table for internal consistency with those found by reading it against the reference rules.

\subsection{Local checks on generated tables}

Each rule specifies four fields, two players and two decision stages. A visibility table records 16 Boolean permissions. A proposal either assigns the fields to observers for both stages or identifies a change in one player's access to a field. We compare tables and proposals with fixed references and check whether each proposal agrees with its own table when both are available.

Six pairs of static and dynamic rules give 12 instances. Two model configurations, three conditions and five repeats per instance yield 360 replies. Condition A requests only a proposal, so we exclude its 120 replies from the table analysis. In B a program derives the proposal from the generated table. In C the model supplies both. Each contributes 120 tables, giving 240 in total.

Each field in these rules is public or private to one player, so the local checker requires at least one observer per field at each stage. A change witness must give distinct before and after values consistent with the table. For a static proposal, at least one proposed partition must agree with both stages.

We use Luna and Sol as shorthand for the model identifiers \texttt{gpt-6-luna} and \texttt{gpt-6.1-sol} returned by OpenAI's Chat Completions API. The archived responses give no dated snapshot identifiers. For Luna we set temperature to 0 and reasoning effort to \texttt{none}. For Sol we set reasoning effort to \texttt{low} and omitted temperature. We collected the original replies on October 30 and the feedback replies on November 4, 2026 (UTC).

We developed the local checker after inspecting the original replies. In this development sample, all 19 incorrect tables came from Luna, leaving Sol's conditional miss fraction undefined. The checker rejected seven of the 19 incorrect tables and none of the 221 correct ones (Table~\ref{tab:local}). As a control, we flipped each of the 16 cells in each of 12 reference tables, one cell at a time. The checker rejected 41 of these 192 perturbations.

\begin{table}[!ht]
\caption{Local rejection of reference-incorrect tables. Each single-cell mutation is derived from a frozen reference.}
\label{tab:local}
\centering
\begin{tabular}{@{}lrrr@{}}
\toprule
Population & Wrong & Rejected & Survived \\
\midrule
Generated tables & $19/240$ & $7/19$ & $12/19$ \\
Single-cell perturbations & $192/192$ & $41/192$ & $151/192$ \\
\bottomrule
\end{tabular}
\end{table}

\paragraph{Errors by rule pair.}
Three of the six rule pairs account for all 19 incorrect tables (Table~\ref{tab:concentration}). The checker rejected both incorrect tables for the fresh code restrictions. The 12 misses came from the other two pairs. Five tables deny player 0 access to a label after player 1 puts it on a public tray. Seven others grant player 0 access to player 1's handbook code when the inspector changes. The rules transfer access only to a fresh assay result. Two of these seven also remove player 1's access. All seven carry a correct witness about the assay. A program derived five witnesses in B. Luna supplied two in C. The handbook error grants a forbidden observation, like the pending bid in Goofspiel. The tray error removes an allowed observation, like the constant key in Table~\ref{tab:bits}. Comparing named fields detects both directions directly. A history comparison can miss a change in field access if the remaining observations already determine that field.

\begin{table}[!ht]
\caption{Development tables by rule pair. Each pair contributes 20 tables per model. The last column counts incorrect tables that passed local checks.}
\label{tab:concentration}
\centering
\begin{tabular}{@{}lrrr@{}}
\toprule
Rule pair & Tables & Wrong & Missed \\
\midrule
Misleading field names & 40 & 10 & 5 \\
Inspector permissions & 40 & 7 & 7 \\
Fresh code restrictions & 40 & 2 & 0 \\
Other three pairs & 120 & 0 & 0 \\
\midrule
Total & 240 & 19 & 12 \\
\bottomrule
\end{tabular}
\end{table}

Across repeated replies, the checker missed 10 of 16 incorrect tables in B and two of three in C. Pooling the tables gives a miss fraction of $12/19$, with more weight on rules that produced more errors. Averaging instead over the three rule pairs with at least one incorrect table gives $(5/10+7/7+0/2)/3=1/2$.

\paragraph{The value of observing a label or handbook code.}
At player 0's second decision, each of the 12 missed tables changes access to exactly one field that the player has not seen before. In a post-hoc calculation we hold the other observations fixed, assign the field a fair bit and award one point for guessing it correctly. We enumerate the four deterministic maps from bits to guesses and retain the maps that are constant within each observation class. Choosing the most likely bit in each class gives the same optimum, even allowing randomization.

In the five tables that hide the label, player 0 can earn $1/2$ by guessing a constant. The rules allow the player to read the label and earn $1$. In the seven tables that expose the handbook, reading the code earns $1$ in the model, while the best legal guess earns $1/2$. The two changes to player 1's access leave this calculation unchanged.

For a bit with probability $p$ of being one, a player who cannot see it earns $\max(p,1-p)$ by choosing the more likely outcome. Observing the bit is therefore worth $\min(p,1-p)$ in this guessing task. The half-point difference comes from the fair draw. If guessing zero earns the point regardless of the draw, the observation is worth zero.

\subsection{Editing a visibility table}

We paired each of the 12 missed tables with a correct control for the same rule. Both models received the rules and a table to rewrite, with no feedback, local feedback or an excerpt highlighting the relevant rule. With the excerpt, Luna gave a correct proposal for every incorrect input, repaired one of the 12 tables and introduced errors in six of the 12 controls. Sol produced correct proposals and tables on all 72 rewrites.

Of the 24 replies from Luna with an excerpt, 17 combined a correct proposal with an incorrect table. In ten, other fields were wrong. In seven, the table contradicted the proposal itself. For example, a proposal made \texttt{public\_label} visible to player 0 while the table omitted it. Comparing the two outputs catches this contradiction even before a reviewer consults the rules.

\section{Related Work}
\label{sec:related}

Johanson et al.~\cite{johanson2012} optimize one player's abstract strategy against a best response in the full game. Kroer and Sandholm~\cite{kroer2014} bound losses when mapping strategies back to the original game. We keep the opponent's deviations available and search over the response partitions themselves for the least cost that preserves a given guarantee.

Konsta et al.~\cite{konsta2024} study observation budgets and reward thresholds in partially observable Markov decision processes. Our cost counts unordered pairs separated by a reply partition, a form of distinction counting~\cite{ellerman2009}. For four bids, blocks of sizes 1 and 3 cost three pairs, while two blocks of size 2 cost four. Both partitions have two classes.

Mensfelt et al.~\cite{mensfelt2024} test whether translations of bimatrix games into Prolog run and match the intended game. GAMA~\cite{gama} adds runtime tests and comparisons with known outcomes. Our changes preserve each terminal payoff but alter the information available before a player acts.

GameInterpreter~\cite{deng2025} extracts information sets, generates game trees and uses execution feedback to debug them. Human evaluators check that indistinguishable nodes share an information set. We automate this particular comparison for aligned histories, return a violating pair and examine its strategic consequences. Different orders of simultaneous moves would require an explicit alignment of histories.

Savani~\cite{savani2026} outlines a test that compares sets of reduced strategies and checks other conditions, including payoff relations. Equal \emph{counts} in our examples need not imply equal sets. Our local comparison identifies witnesses and measures the value of restoring specific permissions.

\section{Limitations}

The support test relies on separate response nodes in the fully revealed game. Merging information sets can couple those choices. In games with persistent private information, a reply may also affect later inferences. The three sizes share one rule set, and the counts depend on how histories are represented. For optimality from the start we solve the three- and four-round instances. At five rounds we compute individual requirements and the SPE minimum only. Our cost gives equal weight to all pairs regardless of reach and leaves the precision of randomization unpriced.

The audit takes the evaluator's interpretation of the rules as its reference. An error shared by the reference and the implementation can pass every pairwise check. The language-model evaluation covers 12 development instances with two decisions each. Repeated responses to these instances provide no measure of performance on new rules.

\section{Discussion and Conclusion}

Starting from the fully revealed value of $-2$, a common reply to bids 1 and 2 in Figure~\ref{fig:goofspiel-leak} raises the first bidder's guarantee by $3/16$. Applied alone to the original game, a common reply to 1 and 4 leaves the guarantee at $-2$. Replying 2 to both sacrifices optimality after bid 4.

Every strategy optimal from the start must distinguish at least 34 pairs beyond the 97 common to all such strategies. Randomization reduces the minimum from 138 to 131. Under subgame perfection, 2,386 common requirements leave 23 additional distinctions, and pure replies suffice. The choice of optimality criterion determines both which bids must be distinguished and whether mixing can reduce the total.

\paragraph{Use of generative AI.}
The author takes responsibility for the mathematical proofs, solver validation and interpretation of the results. OpenAI's ChatGPT and Codex assisted with proof development, coding, and manuscript preparation. Mathematical solvers computed the game values. Section~\ref{sec:llm} analyzes outputs from separate, archived API requests.

\paragraph{Code and data availability.}
The offline replay checks the archived games and translation diagnostics, recomputes the strategy counts and verifies the certificates. Separate tests cover the opening linear programs and inventory-based best responses. Table~\ref{tab:bits} follows by enumerating the four worlds in the text.
\FloatBarrier
\par\smallskip{\small\noindent
\url{https://github.com/Y36366363/Asymmetric_Information_Puzzles}\\
\href{https://github.com/Y36366363/Asymmetric_Information_Puzzles/tree/9baf12a8a35c50f108382317a37cef566fcb0af4/research/workshops/gaiw2027}{Reproduction instructions at commit \texttt{9baf12a} in \texttt{research/workshops/gaiw2027}.}\par}

\clearpage

\end{document}